\documentclass[12pt]{article}

\usepackage[preprint, nonatbib]{scipp}
\usepackage[colorlinks=true,citecolor=blue]{hyperref}
\usepackage{physics}
\usepackage[backend=biber,sorting=none,citestyle=numeric-comp]{biblatex}
\usepackage{comment}

\usepackage[T1]{fontenc}    % use 8-bit T1 fonts
\usepackage{hyperref}       % hyperlinks
\usepackage{url}            % simple URL typesetting
\usepackage{booktabs}       % professional-quality tables
\usepackage{amsfonts}       % blackboard math symbols
\usepackage{nicefrac}       % compact symbols for 1/2, etc.
\usepackage{microtype}      % microtypography
\usepackage{xcolor}         % colors
\usepackage{graphicx}
\usepackage{float}
\usepackage{wrapfig}
\usepackage{amsmath,amssymb}
\usepackage{tikz}
\usepackage{listings}
\usepackage{bold-extra}
\usepackage{orcidlink}

\DeclareFieldFormat{title}{\mkbibquote{#1}}

\title{Evaluation of HEP statistical workspaces in Python using pyhs3}

\author{Giordon Stark$^{1}$\,\orcidlink{0000-0001-6616-3433}, Allexindir Smith$^{2}$\,\orcidlink{0009-0000-6568-9847}, Mike Hance$^{3}$\,\orcidlink{0000-0001-8392-0934}, Daryna Shevchuk$^{4}$\\
{}\\
$^{1}$Enrico Fermi Institute, University of Chicago\\
$^{2}$Brookhaven National Laboratory\\
$^{3}$Santa Cruz Institute for Particle Physics, University of California, Santa Cruz\\
$^{4}$Ukrainian Catholic University\\
{}\\
\href{mailto:gstark@cern.ch}{\texttt{gstark@cern.ch}}
}

\begin{document}

\maketitle

\begin{abstract}
The HEP Statistics Serialization Standard (HS$^3$) describes the statistical
models of high-energy physics analyses, binned or unbinned, in a
human-readable format that does not depend on ROOT. The Python package
\texttt{pyhs3} implements HS$^3$. It validates an HS$^3$ workspace, builds a
PyTensor graph of the joint log-likelihood, and compiles the graph, with a C or
a JAX backend, into a negative log-likelihood with its gradient and Hessian
that general-purpose minimizers use directly. Probability densities are
normalized over their observables within the same graph, and HistFactory
models are converted to and from the \texttt{pyhf} format. The implementation
is compared with a ROOT-based tool on an unbinned likelihood published by
ATLAS for an $HH\to b\bar{b}\gamma\gamma$ search with 169 free parameters, and
the profile likelihoods agree within $7\times10^{-3}$ in $2\Delta\ln L$. For HistFactory models, \texttt{pyhs3} and \texttt{pyhf} agree
to a relative precision of $10^{-10}$.
\end{abstract}

% content.tex -- pyhs3 draft paper (revision 6, 2026-12-17)
%
% Conventions:
%   \fixme{...}  a fact, number, or decision still open. F-numbers key into
%                facts.md / open_questions.md; Q-numbers name a question for a
%                co-author.
%   \pyhsversion the tagged release that every number in the paper refers to;
%                set it once below.
%
% Revision 6: language revised against a section-by-section reading of three
% reference papers (see STYLE.md).
% Revision 7: the VH->WW* comparison with xRooFit (HS3 gallery bundle,
% data/hww_gallery_reference) was dropped; its subsection and figure are in the
% git history before this revision.
% Anything that changes with the code is deferred to the documentation.
%
% Style: no em-dashes in prose; en-dashes only for numeric ranges; do not
% start a sentence with a macro (\pyhs{}, \hsthree{}, \code{...}).

\providecommand{\fixme}[1]{\textcolor{red}{\textbf{[#1]}}}
\providecommand{\missingfigure}[1]{\fbox{\parbox{0.92\linewidth}{\centering\vspace{2.5cm}\textcolor{red}{\textbf{Figure placeholder:} #1}\vspace{2.5cm}}}}
\providecommand{\pyhs}{\texttt{pyhs3}}
\providecommand{\hsthree}{HS$^3$}
\providecommand{\code}[1]{\texttt{#1}}
\providecommand{\pyhsversion}{v0.5.0}
\graphicspath{{./}{figures/}}

%==============================================================================
\section{Introduction}
\label{sec:introduction}

Public likelihoods complement the cross sections and other observables reported by high-energy physics (HEP) analyses. A likelihood encodes how the observed data depend on the parameters of interest and on the nuisance parameters, and its publication allows a result to be reinterpreted and combined with others long after the analysis is complete~\cite{Cranmer:2021urp}. For most of the LHC era, the complete form of an LHC likelihood was a workspace of the ROOT framework~\cite{Brun:1997pa}, a binary file that only ROOT can read. HistFactory models published in the JSON format of \code{pyhf}~\cite{Heinrich:2021gyp,ATL-PHYS-PUB-2019-029} showed that a human-readable format, independent of any one implementation, changes how often likelihoods are published and how widely they are used. The HEP Statistics Serialization Standard (\hsthree)~\cite{Burgard:2026yao} extends this approach from binned HistFactory models to the models that can be expressed in RooFit~\cite{Verkerke:2003ir}, the modelling toolkit of ROOT, binned or unbinned, and ROOT reads and writes \hsthree{} files.

The \hsthree{} standard defines the mathematical content of a model and leaves its evaluation, minimization, and sampling to implementations. A published model is therefore only as useful as the software that can evaluate it, and an independent implementation is the most direct check that a serialized model means what its authors intended.

This paper describes \pyhs{}~\cite{pyhs3}, a Python implementation of \hsthree{}. It reads and validates an \hsthree{} workspace and builds from it a computational graph of the joint log-likelihood with PyTensor~\cite{pytensor}, which compiles the graph and differentiates it automatically. Two design goals follow from the role of the package. A published likelihood evaluated with \pyhs{} must agree with the tools that produced it, and the likelihood must be available as an ordinary function of its parameters, with a gradient, for use with general-purpose minimizers and samplers.

Section~\ref{sec:design} describes the scope of \pyhs{}, Section~\ref{sec:architecture} its structure, and Section~\ref{sec:usage} its interface. Comparisons with a ROOT-based tool on a published ATLAS likelihood and with \code{pyhf} are presented in Section~\ref{sec:validation}, and the current limitations in Section~\ref{sec:outlook}. All results refer to \pyhs{}~\pyhsversion{}; the documentation~\cite{pyhs3docs}, maintained with the code, describes the interface and the numerical methods in full.

%==============================================================================
\section{Design and scope}
\label{sec:design}

The \pyhs{} package is an evaluation engine for \hsthree{} models. It
\begin{itemize}
  \item parses and validates \hsthree{} documents against a typed schema, and names the offending object in each error;
  \item resolves the named references between the objects of a document into a dependency graph;
  \item builds a symbolic expression for each distribution and function, and one expression for the joint log-likelihood of an \hsthree{} likelihood or analysis;
  \item compiles the negative log-likelihood (NLL), its gradient, and its Hessian into functions of a parameter vector, with a C or a JAX~\cite{jax2018github} backend;
  \item generates expected and randomly sampled datasets for binned models;
  \item converts HistFactory models between the \code{pyhf} format and \hsthree{}.
\end{itemize}
It provides no minimizer, test statistic, or hypothesis test. Established packages such as \code{scipy}~\cite{scipy}, \code{iminuit}~\cite{iminuit}, and \code{optimistix}~\cite{optimistix} serve that purpose, and the compiled likelihood is passed to them directly.

The reference implementation of \hsthree{} is part of ROOT, which converts existing RooFit workspaces and produces most \hsthree{} files; a Julia implementation also exists~\cite{Burgard:2026yao}. The \pyhs{} package gives the scientific Python ecosystem access to these files without a ROOT installation. Version~0.5.0 of \pyhs{} implements version~0.2 of the standard. Later versions follow the standard as it evolves and do not keep compatibility with superseded versions of it.

The design of \pyhs{} builds on experience with \code{pyhf}~\cite{Heinrich:2021gyp}. A HistFactory channel in \hsthree{} has the same structure as a \code{pyhf} channel, and \pyhs{} implements the same modifier semantics and interpolation schemes, so that a \code{pyhf} model converted to \hsthree{} evaluates to the same likelihood (Section~\ref{sec:val-pyhf}). The difference lies in the evaluation. The \code{pyhf} package evaluates a fixed tensor pipeline specialized to HistFactory, whereas \pyhs{} builds a general expression graph for any \hsthree{} model and leaves its optimization to the compiler, at the cost of a compilation time that grows with the size of the graph (Section~\ref{sec:outlook}).

The supported components include: the HistFactory model; the probability densities most often exported from RooFit, such as the Gaussian, exponential, polynomial, Crystal Ball, and ARGUS shapes; mixtures and products of densities; densities and functions defined by mathematical expressions; and the RooFit interpolation functions used for systematic variations. Types specific to other frameworks are supported provisionally. The documentation~\cite{pyhs3docs} lists the supported types and the normalization method used for each.

%==============================================================================
\section{Architecture}
\label{sec:architecture}

\begin{figure}[htbp]
  \centering
  \includegraphics[width=0.8\linewidth]{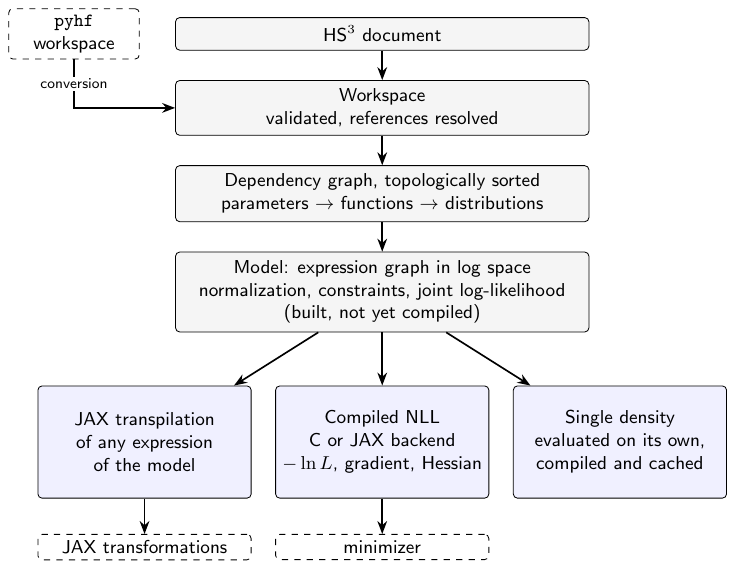}
  \caption{Stages in building and evaluating a model with \pyhs{}. The expression graph is built when the model is constructed and compiled when it is first evaluated, as a compiled NLL, as a JAX function, or for a single density.}
  \label{fig:pipeline}
\end{figure}

Figure~\ref{fig:pipeline} shows the stages through which an \hsthree{} document becomes a compiled likelihood. Each stage is described in detail in the documentation~\cite{pyhs3docs}.

\subsection{From a document to an expression graph}
\label{sec:graph}

Each section of an \hsthree{} document, and each object type within it, is represented by a validated data model built with \code{pydantic}~\cite{pydantic}. Malformed input is rejected before any computation, with a message that names the object concerned. The named references between objects are then resolved, and each analysis is checked for completeness; for example, every free parameter needs a domain and a starting value.

Distributions and functions refer to each other by name and may appear in any order. Their references form a directed acyclic graph, which is sorted topologically~\cite{rustworkx} so that each object is built after its dependencies. Only the objects reachable from the requested likelihood are built. A name that is referenced but never defined is a parameter and becomes an input of the graph. Parameters declared constant are folded into the graph instead, which lets the compiler simplify every expression that depends only on constants. Parameter bounds are passed to the minimizer and are not imposed in the graph.

Observables are vectors. The likelihood of an unbinned dataset is therefore a single vectorized expression over all events, without a loop. Ordinary parameters can be made vectors in the same way, to evaluate a model at many parameter points at once, and the two broadcast against each other.

\subsection{Normalization and extended terms}
\label{sec:normalization}

Every probability density is normalized over the domain of its observable, as in RooFit. Each density is built in log space,
\begin{equation}
  \log p(x\,|\,\theta) = \log f(x\,|\,\theta) - \log\!\int_{x_\mathrm{min}}^{x_\mathrm{max}} f(x'\,|\,\theta)\,\dd{x'},
\end{equation}
where $f$ is the unnormalized density and $\theta$ its parameters. The integral is evaluated in closed form where the antiderivative is known, and otherwise by fixed-order Gauss--Legendre quadrature within the same expression graph. The normalization is then differentiated and optimized together with the rest of the model, and a fixed number of quadrature nodes keeps the graph static, as compilation requires. Composite densities are normalized through their components. HistFactory channels need no integral. The standard does not specify which variable of a density is the random variable, and \pyhs{} normalizes over the variable that the density names as its observable, as RooFit does.

An extended mixture adds a Poisson term for the observed number of events, and a HistFactory channel adds the constraint terms of its modifiers. A nuisance parameter shared by several channels is constrained once in the joint likelihood.

\subsection{HistFactory}
\label{sec:histfactory}

The HistFactory implementation follows the specification of Ref.~\cite{Cranmer:1456844} and the conventions of \code{pyhf}, including the interpolation schemes, the Barlow--Beeston-lite treatment of statistical uncertainties~\cite{Barlow:1993dm}, and the constraint terms. Its interpolation functions are tested against those of \code{pyhf}.

\subsection{The joint likelihood and compilation}
\label{sec:logprob}

The joint log-likelihood of an \hsthree{} likelihood or analysis is one expression, a sum of per-channel and constraint terms in log space. In log space, models with many bins do not suffer the underflow that the product of per-bin probabilities would.

RooFit evaluates a multi-channel model as a single density over the observable and a channel index, and normalizes over the channel index like any other observable. In \pyhs{} the joint likelihood is a sum of independent per-channel terms. The two conventions give the same likelihood ratios, and hence the same intervals, limits, and $p$-values, but their absolute NLL values differ by a constant. For a dataset with total event weight $W$ in $n_\mathrm{ch}$ channels,
\begin{equation}
  \mathrm{NLL}_\mathrm{RooFit} = \mathrm{NLL}_{\pyhs} + W \ln n_\mathrm{ch}.
\end{equation}
The documentation~\cite{pyhs3docs} derives this relation and describes the other conventions that change only the absolute value of the NLL.

The NLL is compiled into a function of the vector of free parameters that returns its value and gradient from one evaluation, together with the Hessian on request and the parameter bounds and starting values. The C backend compiles the graph through PyTensor. The JAX backend transpiles the same graph to JAX and compiles it with XLA, and it can also evaluate a batch of parameter vectors in one call. Any expression of the model can be transpiled to a JAX function, to which automatic differentiation, compilation, and vectorization in JAX apply directly. Compiled functions can be stored on disk and reloaded without recompilation.

%==============================================================================
\section{Using pyhs3}
\label{sec:usage}

The package is distributed through PyPI~\cite{pypi:pyhs3} and conda-forge~\cite{condaforge} under the Apache 2.0 license. A fit loads a workspace, builds the model of an analysis, compiles its NLL, and passes the result to a minimizer. Listing~\ref{lst:fit} shows an unconditional fit with \pyhs{}~\pyhsversion{} and \code{iminuit}.
\begin{lstlisting}[language=Python, caption={Unconditional fit of the model of an analysis with \pyhs{}~\pyhsversion{} and \code{iminuit}.}, label={lst:fit}]
import pyhs3
from iminuit import Minuit

ws = pyhs3.Workspace.load("workspace.json")
nll = ws.model("analysis").compile_nll()  # -ln L and its gradient

m = Minuit(nll.value, nll.initial, grad=nll.grad, name=nll.parameter_names)
m.limits = nll.bounds
m.errordef = Minuit.LIKELIHOOD
m.migrad()
\end{lstlisting}
The compiled NLL also identifies the parameters of interest, so a profile likelihood scan fixes one of them and repeats the fit. For binned models, the NLL can be compiled with the observed data as an input, and pseudo-experiments generated by the model are then evaluated without recompilation.

A command-line interface performs the common operations on a workspace without any Python code, as in Listing~\ref{lst:cli}.
\begin{lstlisting}[language=bash, caption={Command-line operations on a workspace with \pyhs{}~\pyhsversion{}.}, label={lst:cli}]
pyhs3 validate workspace.json
pyhs3 inspect workspace.json
pyhs3 nll workspace.json --analysis analysis -p mu=1.0
pyhs3 convert to-hs3 pyhf_workspace.json -o workspace.json
\end{lstlisting}
The first two commands check a workspace against the standard and summarize its contents, the third evaluates $-2\ln L$ at a given point, and the last converts a \code{pyhf} workspace to \hsthree{}. The commands and their options can change between versions; the documentation~\cite{pyhs3docs} describes those of the current version, together with the Python interface.

%==============================================================================
\section{Validation}
\label{sec:validation}

The likelihood evaluated by \pyhs{} on a published \hsthree{} model is compared with the likelihood evaluated by the ROOT-based tool used in the analysis, for an unbinned ATLAS likelihood exported to \hsthree{} by ROOT. This comparison tests the normalization of continuous densities. The compared quantity is the profile likelihood, $2\Delta\ln L(\mu)$, which is what an analysis reports. The HistFactory implementation is compared with \code{pyhf}.

\subsection{Method}
\label{sec:val-method}

The \pyhs{} likelihood is evaluated at the conditional best-fit parameters found by the reference tool. This fixed-point comparison involves no minimizer on the \pyhs{} side and tests the evaluation of the likelihood alone. Each curve is shifted so that its minimum is zero, and the residual is $\Delta\ln L_{\pyhs} - \Delta\ln L_\mathrm{ref}$. The values behind each figure and the scripts that produce them are available in Ref.~\cite{pyhs3validation}.

\subsection{Unbinned model: ATLAS \texorpdfstring{$HH\to b\bar{b}\gamma\gamma$}{HH to bbgammagamma}}
\label{sec:val-unbinned}

The likelihood is the unbinned model of the ATLAS search for non-resonant Higgs boson pair production in the $b\bar b\gamma\gamma$ final state~\cite{ATLAS:2025hhd}, published on HEPData in the \hsthree{} format~\cite{hepdata:hhbbyy}. It is an extended unbinned fit of the diphoton invariant mass in 14 categories. Each category is a mixture of a double-sided Crystal Ball signal shape and a smooth background shape. The signal yields depend on $\mu_{HH}$ and on Gaussian-constrained nuisance parameters, and the shape parameters are interpolated between systematic variations. The model has 169 free parameters.

The reference tool is \code{quickFit}~\cite{quickfit}, a fitting tool built on RooFit, run on the original workspace at 28 values of $\mu_{HH}$ between $-0.2$ and $2.5$. At each point, the \pyhs{} likelihood is evaluated at the conditional best-fit parameters found by \code{quickFit}.

\begin{figure}[htbp]
  \centering
  \includegraphics[width=0.7\linewidth]{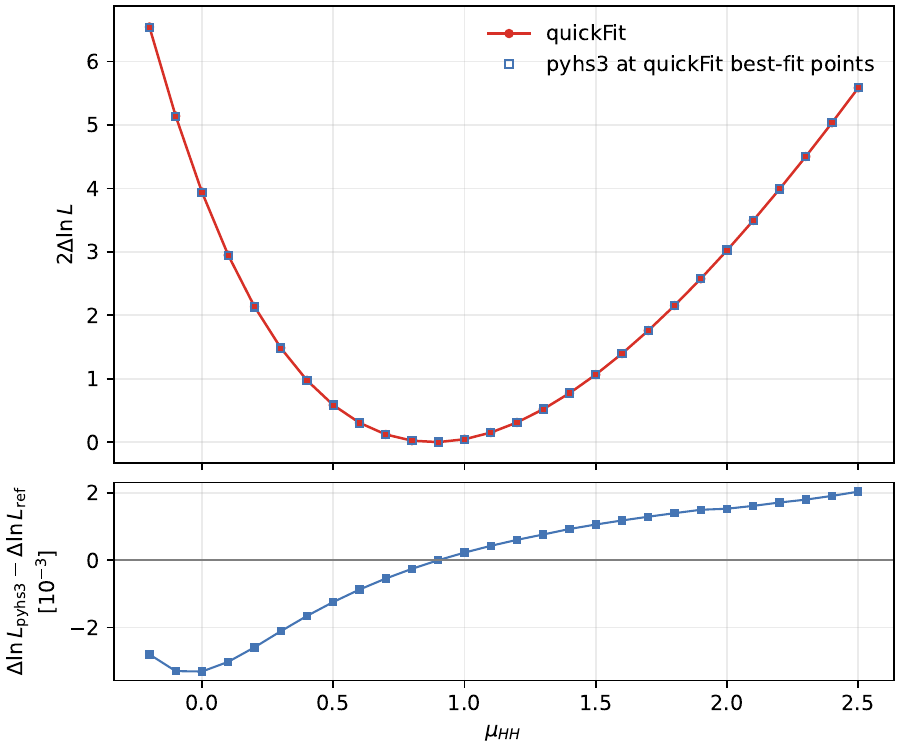}
  \caption{Profile likelihood scan of $\mu_{HH}$ for the unbinned ATLAS $HH\to b\bar b\gamma\gamma$ likelihood, from \code{quickFit} and from \pyhs{} evaluated at the conditional best-fit parameters found by \code{quickFit}. Each curve is shifted to its minimum. The lower panel shows $\Delta\ln L$ from \pyhs{} minus $\Delta\ln L$ from \code{quickFit}, in units of $10^{-3}$.}
  \label{fig:bbyy}
\end{figure}

The absolute NLL values differ by the constant of Section~\ref{sec:logprob}. With a total event weight $W=635$ in $n_\mathrm{ch}=14$ categories, $W\ln n_\mathrm{ch}=1675.80$, which is the observed difference at every scan point. Simplified workspaces with one to many categories show the same behavior: the difference vanishes for a single category and otherwise follows $W\ln n_\mathrm{ch}$ within numerical precision.

After this constant is subtracted, the absolute NLL values agree within $5.4\times10^{-3}$, a few parts in $10^{6}$ of their magnitude. The profile likelihood curves agree within $3.3\times10^{-3}$ in $\Delta\ln L$, and both minima are at $\mu_{HH}=0.9$ on the scan grid (Figure~\ref{fig:bbyy}). The residual varies smoothly with $\mu_{HH}$. With no minimizer involved, it reflects a difference in the evaluation of the likelihood at identical parameter values, most likely in the normalization integrals, which the two tools compute differently; a small difference in the normalization of the signal shape gives a residual that grows with the signal fraction, as observed. A tighter tolerance for the numerical integration in RooFit does not change the residual appreciably.

\subsection{Binned models: \texorpdfstring{\code{pyhf}}{pyhf}}
\label{sec:val-pyhf}

The HistFactory implementation is compared with \code{pyhf} on the \code{pyhf} example models and on the published likelihood of an ATLAS search for bottom squarks~\cite{ATLAS:2019gdh,hepdata:sbottom}, converted from the \code{pyhf} format to \hsthree{}. The absolute log-likelihoods agree to a relative precision of $10^{-10}$ at the starting point and at the best fit. The one exception is a documented convention: \code{pyhf} assigns a constant constraint term to bins with no statistical uncertainty or no yield, and \pyhs{} does not. The interpolation schemes and the individual modifiers are compared in the same way, as part of the test suite of \pyhs{}.

%==============================================================================
\section{Limitations and outlook}
\label{sec:outlook}

The next version of the \hsthree{} standard changes the structure of several object types, and support for it is the next step in the development of \pyhs{}. The likelihoods that will be published in that version are the next validation targets.

Compilation is the largest fixed cost of using \pyhs{}, and it grows with the size of the graph. For HistFactory models, building the modifiers of each channel as vectorized operations, as is already done for interpolation functions, reduces the graph accordingly.

Some probability densities that RooFit can export are not yet supported, nor are densities of more than one observable, for which the standard does not yet specify the variables of normalization. Pseudo-experiments are available for binned models only. The documentation~\cite{pyhs3docs} and the issue tracker of the project record the status of each of these items.

%==============================================================================
\section{Summary}
\label{sec:summary}

The \pyhs{} package is a Python implementation of the HEP Statistics Serialization Standard that builds a compiled, differentiable likelihood from an \hsthree{} model. For an unbinned mixture likelihood published by ATLAS, the \pyhs{} and \code{quickFit} profile likelihoods agree within $6.6\times10^{-3}$ in $2\Delta\ln L$, and the absolute values differ by the expected parameter-independent constant. For HistFactory models converted from \code{pyhf}, the two implementations agree to a relative precision of $10^{-10}$. The code, the documentation, and the inputs to the validation are publicly available~\cite{pyhs3,pyhs3docs}.

% acknowledgments.tex
\section*{Acknowledgments}

This work was supported by the U.S.\ Department of Energy (DOE) Office of High Energy Physics under Grant No.\ DE-SC0010107, and by the National Science Foundation (NSF) under Cooperative Agreements OAC-1836650 and PHY-2323298 (IRIS-HEP). Daryna Shevchuk's work on benchmarking and profiling \pyhs{} was carried out as an IRIS-HEP Fellow from June to August 2026, supported by the same agreements. Any opinions, findings, conclusions or recommendations expressed in this material are those of the authors and do not necessarily reflect the views of the NSF.

Part of this work was carried out in conjunction with the DEMOS consortium, which is supported by the German Federal Ministry of Research, Technology and Space (BMFTR) within the ErUM-Data programme under grant FKZ 05D25PC1. The authors received no financial support from DEMOS.

We thank Carsten Burgard, Jonas Rembser, and the \hsthree{} developers for the standard, the ROOT export tooling, and many discussions; Simon Cello for feedback on the HistFactory implementation and comparisons with xRooFit; Henry Schreiner for the log-space evaluation pipeline and the interpolation-code work; Caspar Schmitt for porting the basic distributions to \code{pytensor-distributions}; Mohamed Aly for the function-naming fix; the ATLAS $HH\to b\bar b\gamma\gamma$ analysis team, and Alex Wang in particular, for the workspace and for guidance on the \code{quickFit} reference; and Lukas Heinrich and Matthew Feickert, who develop \code{pyhf} together with one of us (G.S.), for many years of collaboration on it. We acknowledge the computing resources of the University of Chicago Analysis Facility and the University of California, Santa Cruz. 

%\fixme{Mike Hance: correct the description of slugpu and add any required acknowledgment wording}
% Done, just acknowledge UCSC

During the development of \pyhs{} and of the scripts used for the validation in this paper, the authors used Claude Code (Anthropic) to assist in writing, testing and running code. After using this tool, the authors reviewed and edited the code as needed and take full responsibility for the software and the results presented in this publication.

\printbibliography

\end{document}